**Research Article**

# Design, fabrication and stereo correspondence evaluation of an all-refractive irregular lens array for endoscopic 3D metrology

Thomas Flügel-Paul[1,*], Axel Bodemann[1], Guido Pongs[2], Christian Franke[3,4,5] and Andreas Walter Stark[3,*]

[1] Fraunhofer Institute for Applied Optics and Precision Engineering, 07745 Jena, Germany
[2] Ingeneric GmbH, 52499 Baesweiler, Germany
[3] Friedrich-Schiller-Universität Jena, Institute for Applied Optics and Biophysics, 07737 Jena, Germany
[4] Jena Center for Soft Matter, Friedrich Schiller University Jena, Jena, 07743, Germany
[5] Abbe Center of Photonics Friedrich Schiller University Jena, Jena, 07743, Germany

**Abstract** – Structured-light projection for endoscopic 3D metrology requires compact optics that can generate distinct illumination patterns within the limited space of a probe head. We present an all-refractive pattern generator based on an irregular lens array that operates without active electronic components at the distal end. The array comprises approximately 10,000 spherical facets whose positions and apertures encode a prescribed quasi-binary intensity distribution. The optical design uses laterally displaced fiber outputs to shift the projected pattern by selecting the illumination fiber at the proximal end. We fabricated the array by precision glass molding and evaluated the projected patterns in a stereo imaging experiment. For the stereo experiment, we generated seven pattern positions by mechanically displacing the projection optics and recorded a stereo image pair at each position. Each reference window was matched across the full right camera view. Within a selected region of the illuminated surface, all 66,710 evaluated windows yielded a maximum zero-mean normalized cross-correlation (ZNCC) above 0.90, with a mean margin of 0.183 over the strongest competing peak. These results support the use of the projected patterns for stereo correspondence.

## 1. Introduction

Three-dimensional optical measurement based on structured light projection is well established in industrial metrology [1,2] also for different materials and small measurement volumes [3,4], yet its transfer to endoscopic applications introduces several non-trivial challenges. The severe spatial limitations of endoscopic systems demand extreme miniaturization of all optical components within the sensor head [5]. Moreover, in inspection scenarios involving potentially explosive atmospheres — as encountered in hydrogen infrastructure or aerospace propulsion systems — regulatory safety requirements limit the integration of any active electronic components, restricting the use of any electronics at the distal end of the endoscopic equipment.

Conventional optical 3D surface measurement technologies typically rely on the projection of a known pattern onto an unknown object. The pattern is then imaged via a stereoscopic camera setup which allows to retrieve the object’s surface by determining point correspondences between the two images. Alternatively, one can use a single camera in combination with multiple and strictly repeatable patterns that are projected into the measurement volume during the measurement process. Preferably, these patterns are generated directly at the distal end of the endoscopic optical setup [6] to avoid potential interference from endoscope movements.

In this contribution we focus on design and manufacturing of a specific, purely passive, aka free of electronic devices, pattern projection optics relying on freeform optical elements that transform an incoherent light source into complex, well-defined intensity distributions through deterministic wavefront shaping [7]. Our optical design targets a field of view of up to 90 degrees to maximize surface coverage while addressing the resulting challenges in aberration correction and projection uniformity. We describe a flexible design algorithm for freeform optical elements capable of generating arbitrary quasi-binary light patterns, present first results on manufactured samples molded into glass, and conclude with initial measurement results. The optical concept, glass molding of the lens array and initial projection experiments were reported at EOSAM 2026 [8]. Here, we describe the surface design in detail, present interferometric measurements of the molding tool and evaluate how distinctly a sequence of seven projected patterns can be matched between two camera views.

[*] Corresponding authors: thomas.fluegel-paul@iof.fraunhofer.de (Thomas Flügel-Paul), andreas.stark@uni-jena.de (Andreas Walter Stark)

## 2. Pattern Requirements & Optical Design

A typical target pattern which can be exploited in 3D metrology is shown on the right side of Figure 1. In its simplest form it is a binary light pattern (either white or dark) where the feature’s lateral correlation length is limited to values close to the feature size itself. Most notably, any periodic replications or any long-scale correlations of patterns must be avoided to ensure uniqueness for the 3D reconstruction algorithm.

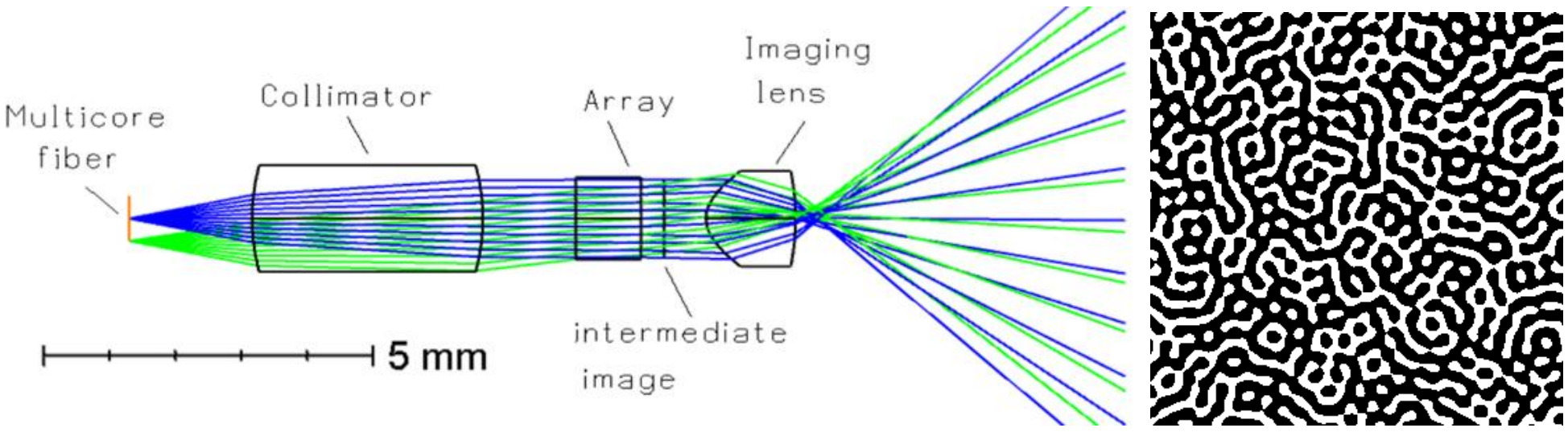

**Fig. 1.** Left: Optical System Layout of an incoherent wide-FOV pattern generator exploiting an irregular lens array [8]. Right: Typical target design pattern.

A simple yet very powerful optical projection configuration to generate multiple and strictly repeatable patterns, is shown in Figure 1. It consists of a set of “point sources” which are laterally shifted to each other (the sketch only shows two of them, being the origins of the blue and green ray bundles). These “point sources” are realized by the end facets of optical multi-mode fibers which are mechanically bundled in order to fix their mutual locations. Furthermore, light coupling into the fibers is controlled at the proximal end of the endoscope where various time sequences can be flexibly programmed and applied. Most notably, each fiber can be activated separately such that the following optics at the distal end is only illuminated through one fiber at a time. Each fiber can therefore produce one pattern, similar to the others but shifted laterally. After passing the collimator, the light illuminates a freeform optical surface (labelled “array” in the above figure) and generates an intermediate image which is projected into the measurement volume by the final imaging lens. The actual magic of the pattern generation process is encoded into the freeform surface. It is a purely refractive element without suffering from losses as conventional projection approaches relying on absorptive slides do. Irregular microlens arrays have also been used for maskless beam shaping in the far field [9] and in the design of automotive low-beam headlights [10].

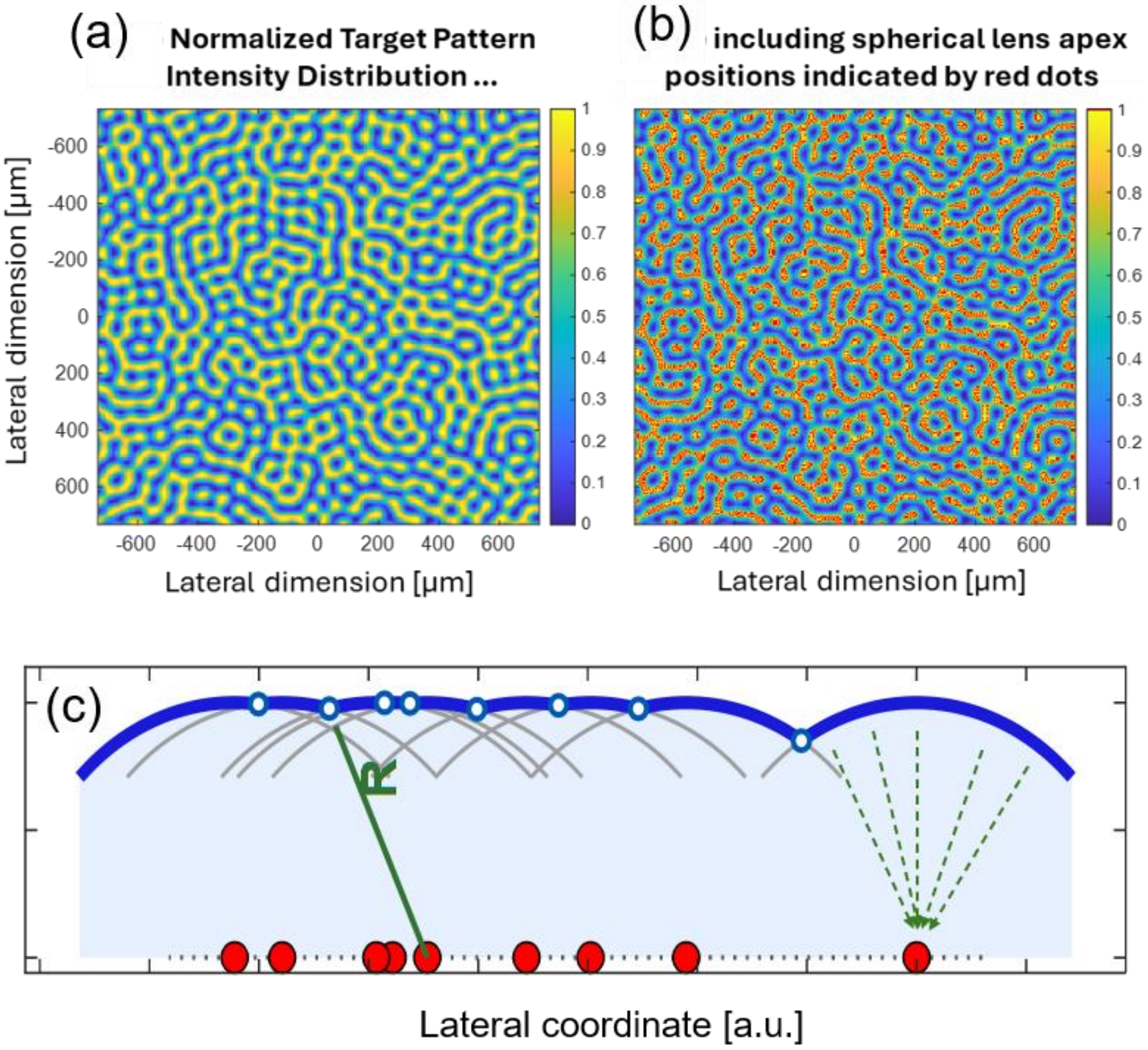

**Fig. 2.** (a) Normalized grayscale intensity distribution of the target pattern for structured illumination. (b) The same distribution with a binary and diluted version overlayed in red color. (c) Fundamental idea of the optical design mechanism. Each “red” pixel is interpreted as a bright focal spot in the image plane of the freeform surface. The surface itself is established by a collection/overlay of spherical lens-lets with their lateral apex coordinates coinciding with those of the associated pixel.

In order to generate the surface height profile of the freeform element, we have developed a suitable design algorithm relying on the following design principles. Papas et al. [11] designed arrays of optical surface patches to form a prescribed image by focusing light into a set of Gaussian spots. In our design, the local density of spots defines the target pattern. Starting point is the (grayscale) target intensity distribution which shall be generated by the freeform optical element within the intermediate image plane (see Fig 2a). The distribution is first binarized using a suitable threshold. Following to this, the bright parts of the binary pattern are purposefully “populated” by a homogeneous pattern of dots with adjustable number density (the red dots in Fig 2b). Up to this point the design approach is solely relying on image manipulation algorithms without exploiting any optical engineering expertise so far.

In what follows we consider all of the target’s pattern “red spots” to be foci which are generated by the freeform optical surface. Therefore, the intermediate image is generated by a collection of fine spots which may vary in spatial density similar to the half-tone technique used in traditional newspaper printing. Since the freeform surface is illuminated with a collimated beam, a particular spot at a certain position in image space can be simply generated via a spherical surface (a so-called lens-let) with its apex position determined by the associated spot position itself.

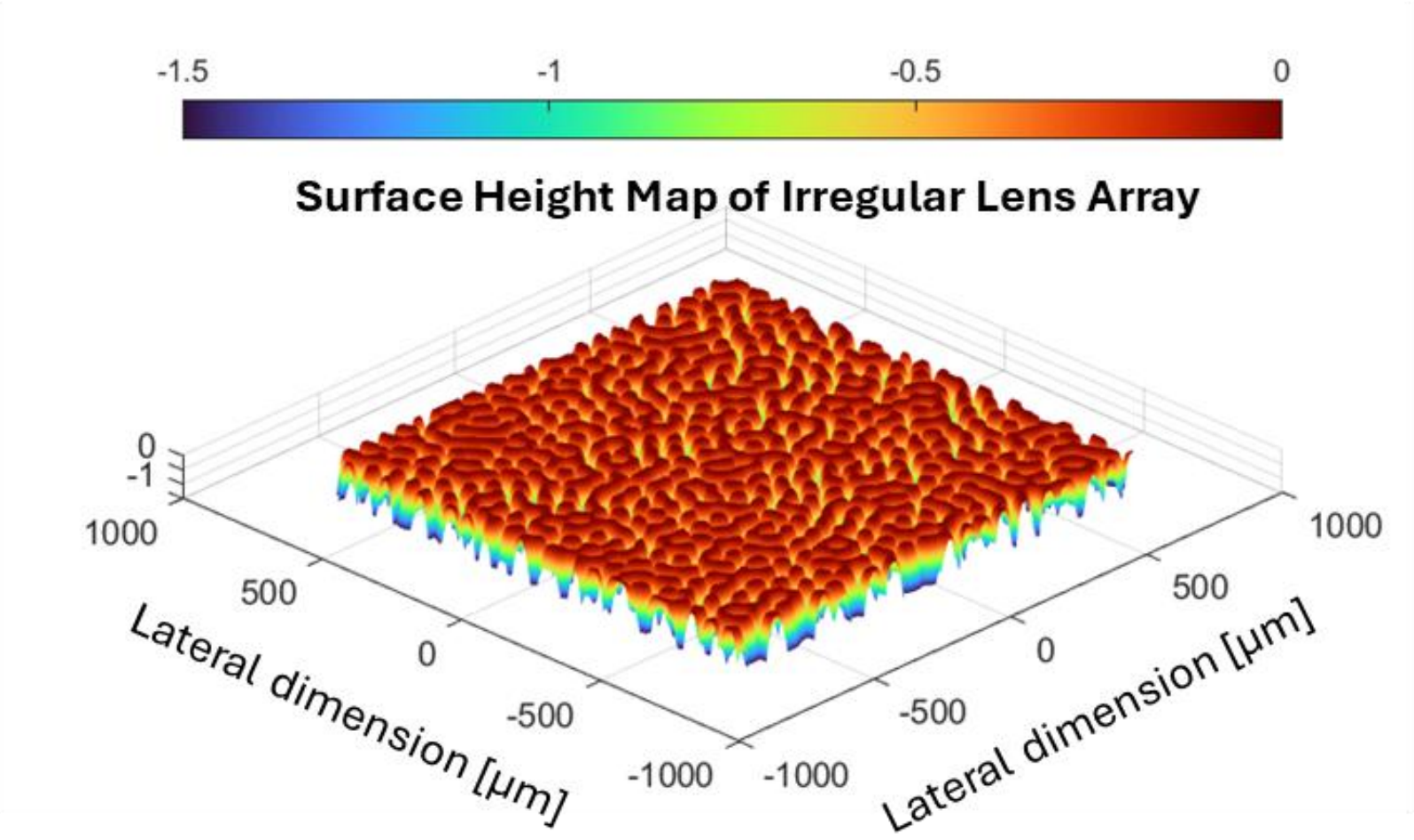

**Fig. 3.** Generated freeform optical surface being established by a collection of spherical lens-lets with highly irregular lateral placement.

The size of the lens-let can be used to control the spot’s brightness. Accepting such simple design mechanism, the generation of the overall surface profile is performed by translating each spot (red dot in Fig 2b) into a facet of spherical shape at the free-form elements surface. The apex position of such facet is equal to the associated spot’s position if perpendicular incidence of the illuminating wavefront is assumed. The distance between adjacent or neighboring lens-let facets is not equidistant nor even regular in any mathematical terms, and the combined surface structure is eventually simply generated by a maximum-operation taking into account all of the spherical lens-lets throughout the aperture of the element. The design mechanism is schematically sketched in Fig. 2c.

The resulting freeform surface is a continuous but non-differentiable surface height profile which is composed by a number of spherical facets, hence legitimating us to understand its functionality and even structure to be those of an irregular lens array (ILA). The calculated final surface as depicted in Fig 3 is composed of approx. 10000 spherical surface facets rendering it impossible to the human eye to recognize any traces of a typical lens array anymore.

## 3. Sample Manufacturing

Precision glass molding is an established method for fabricating optical components [12], including lens arrays and freeform optics [13]. We used this process to replicate the irregular lens array in glass from an ultra-precision-ground molding tool (Fig. 4).

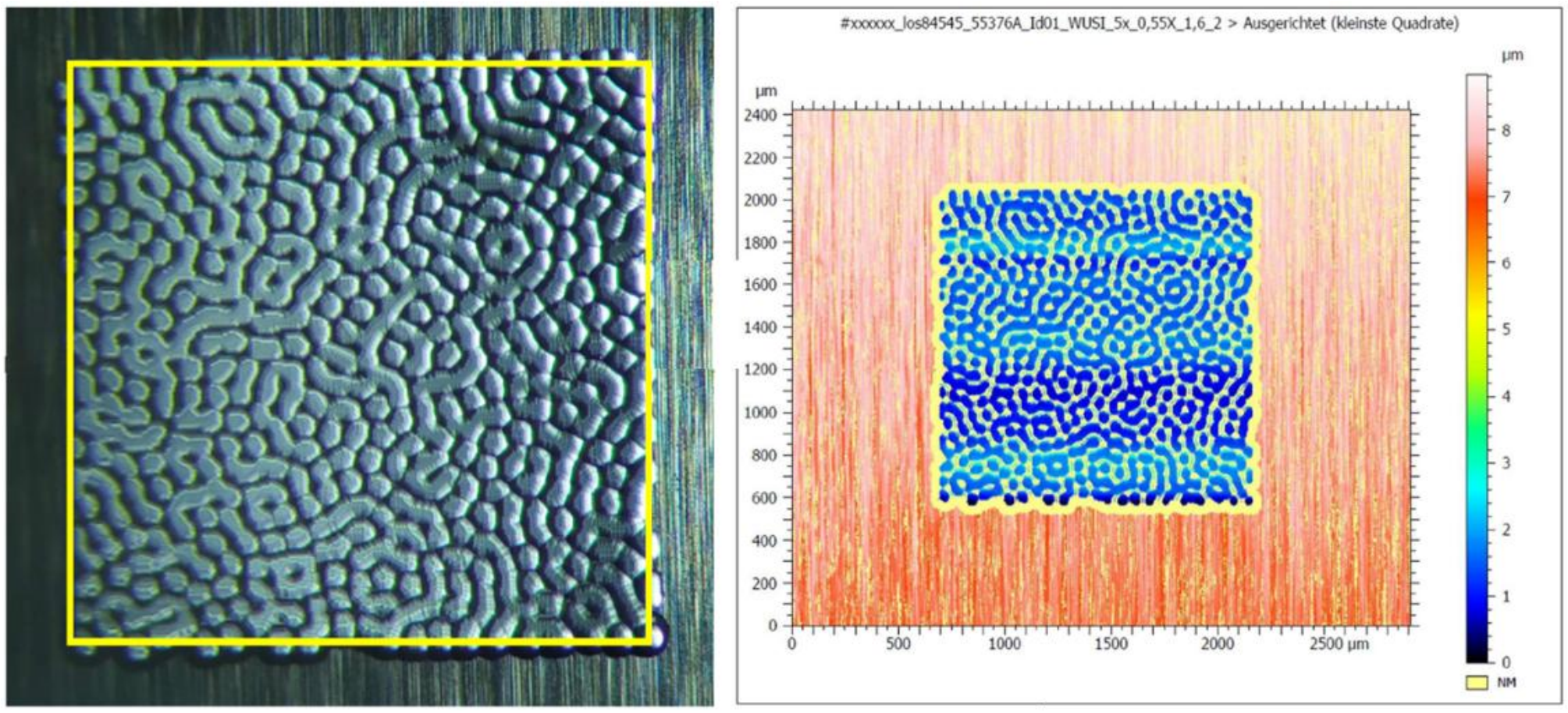

**Fig. 4.** Visible light photograph (left) and surface height measurement using white-light-interferometry (right) of the molding tool after ultra-precision grinding.

A photograph as well as a surface height map of the manufactured tooling element used for later transfer of the pattern into molded glass is shown in Fig. 4. The molding tool was processed using a thin diamond grinding wheel with a radius selected to carve the spherical facets of the ILA. The molding tool’s machining time was about 48 hours due to the fine features of the ILA surface. Surface inspection via white-light-interferometry revealed a wave-shaped, small-amplitude variation of the overall surface (see right of Fig. 4) which is most likely attributed to small temperature drifts during the very long manufacturing time. Eventually, the tooling as well as the subsequent molding process was very successful as it was impressively verified by first measurements using a rough-and-ready setup as presented in the following section.

## 4. First Lab Results and Verification of the Design approach

The usage of this custom-designed free-form element (aka irregular lens array) for structured light illumination targets on endoscopic applications requiring compact volume, large field of view and high efficiency. However, the optical design approach as described in section 2 is very flexible. Since the ILA just generates an intermediate image any suitable imaging optics can be used to project this image into the far field. We have thus used a commercial microscope objective in order to verify the optical design approach as well as the manufacturing technology used to generate sample ILAs. The results are presented in Fig. 5.

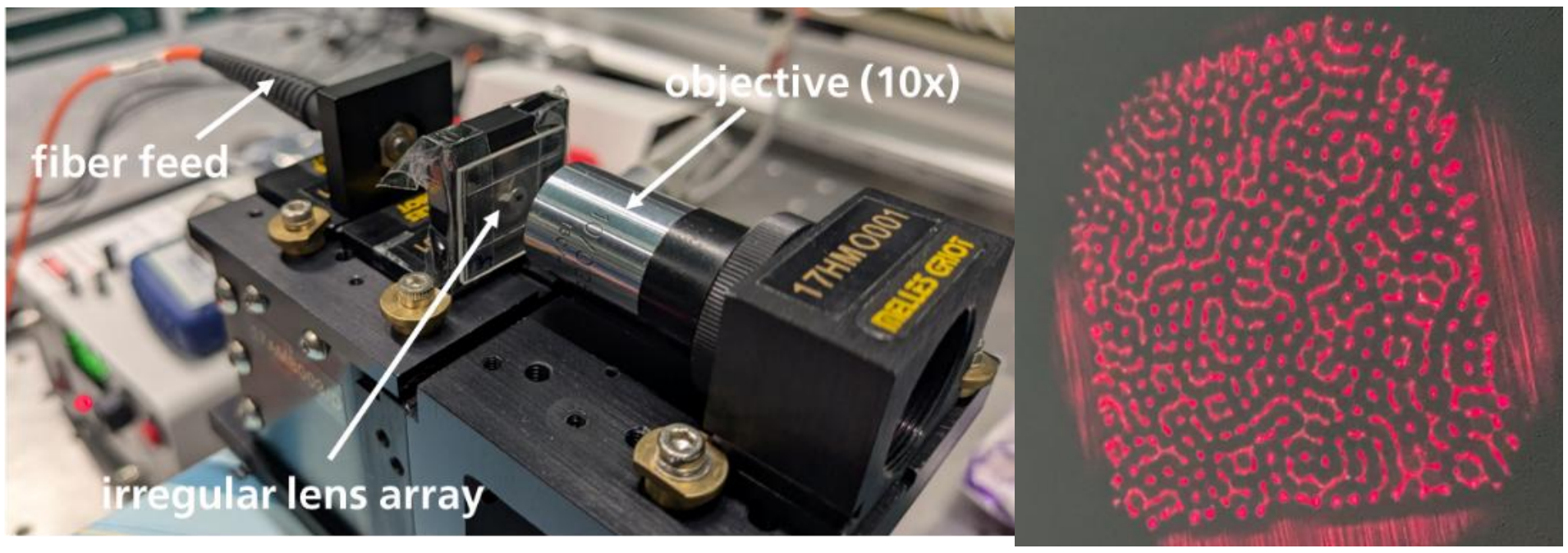

**Fig. 5.** Left: Photograph of lab setup including a sample ILA used for verification measurements. Right: generated light pattern imaged on a screen ~80cm behind the imaging objective. A multimode fiber-coupled red laser source was used for illumination[8].

To showcase the optical principle and robustness of the here developed method, we have decided to omit the collimation optics at all and instead placed a fixed aperture in front of the ILA which simultaneously acts as its mechanical mount. In this implementation the well powered laser source (up to 200mW) is able to compensate possible losses, allowing for a suitable overall signal quality. The screen shot in the right of Fig. 5 nicely resembles the unique structure shape of the target pattern. Moreover, the overall brightness is uniformly distributed, and the contrast of the shapes is well established giving no hint for any severe manufacturing problems. Eventually, the contrast and width of the light structures can be adjusted due to the nature of the overall configuration just by slightly changing the distance between ILA and the imaging objective which leads to a (de)focusing of the light pattern. Figure 5 shows the pattern projected onto a screen. To assess whether the projected patterns provide distinctive features for stereo matching, we recorded a sequence of seven stereo image pairs of a reference plane with a planarity $< 1$ µm at a working distance of approx. 4 cm.

## 5. Stereo correspondence using the projected pattern sequence

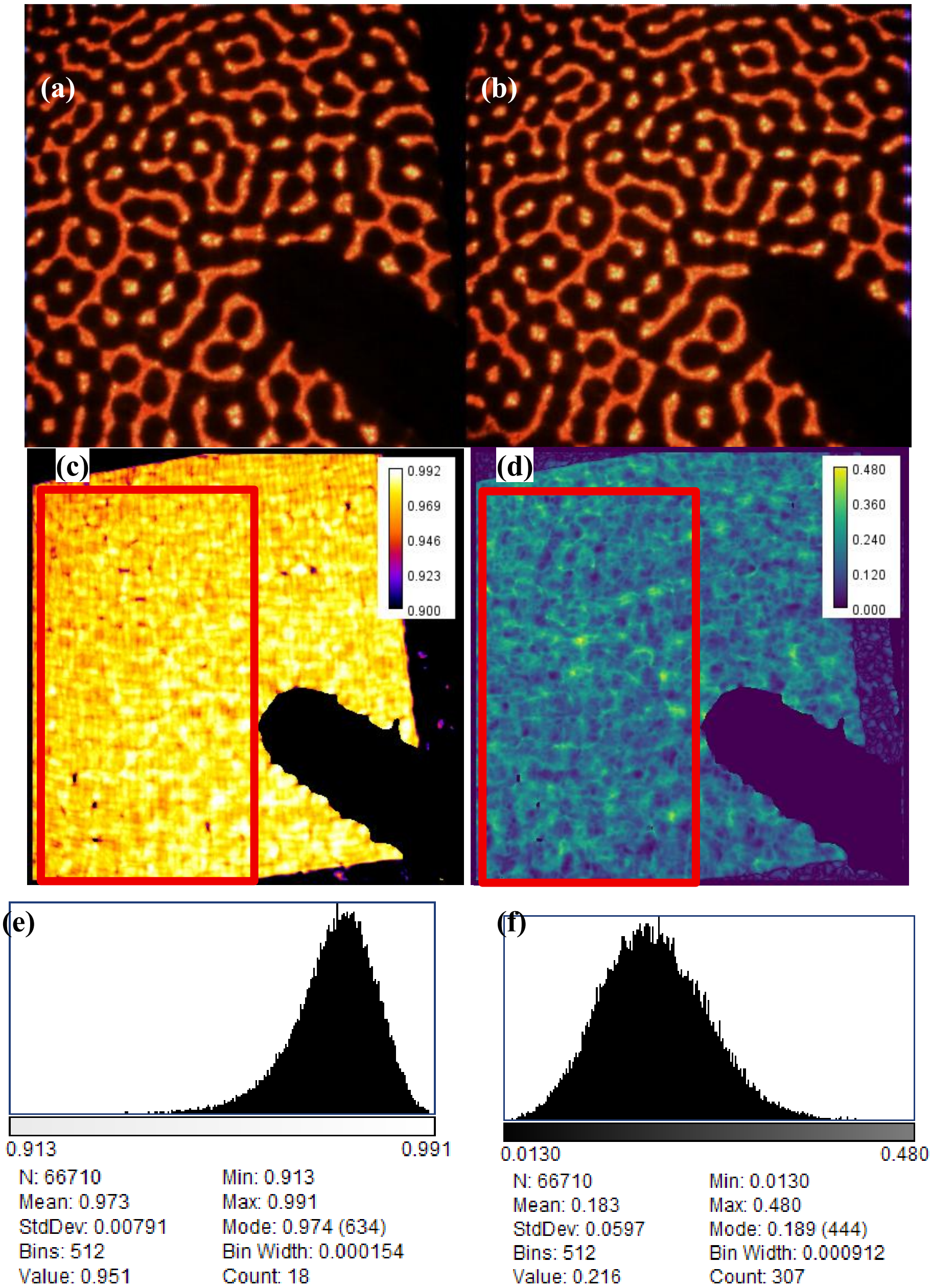

**Fig. 6.** Stereo correspondence for seven projected patterns. (a,b) Left and right views for the first pattern. (c) Maximum ZNCC $r_1$ for each eligible 11 x 11 x 7 reference window. (d) Margin $\Delta r = r_1 - r_2$, where $r_2$ is the strongest competing peak outside an 11 x 11-pixel neighborhood of the best match. Both maps use left-image coordinates. (e,f) Histograms for the 66,710 window centers in the ROI outlined in red in (c) and (d).

The cameras and target remained fixed while we changed the projected pattern by movement of the projection optics. Figure 6(a,b) shows the left and right views for the first pattern in the sequence.

Using all seven image pairs, we evaluated how closely each local region in the left view matched its best candidate in the right view and how clearly this candidate could be distinguished from competing matches. Following the spatiotemporal correlation approach of Harendt et al. [14], for each eligible pixel in the left view, we extracted an 11 × 11 pixel window at the same position in all seven images. We compared the resulting block with blocks of the same size at all eligible integer-pixel positions in the right view, without restricting the search to an epipolar line. For each candidate position, we calculated a single zero-mean normalized cross-correlation (ZNCC) coefficient over all 847 intensity samples, pairing the two views by pattern state. Only complete blocks with an intensity standard deviation of at least 10 grey levels on the 8-bit scale were eligible in either view. We recorded the highest coefficient $r_1$, and its margin $\Delta r$ over the strongest competing local maximum $r_2$, with $\Delta r = r_1 - r_2$, comparable to [15]. To identify $r_2$, we excluded an 11 × 11-pixel neighbourhood centred on the position of $r_1$ in the right view.

Within the region of interest outlined in Fig. 6(c), the maximum ZNCC ranged from 0.913 to 0.991, with a mean of 0.973 across 66,710 evaluated window centers (Fig. 6e). The margin over the strongest competing peak ranged from 0.013 to 0.480, with a mean of 0.183 (Fig. 6f). The full-field map also shows where correspondence was more ambiguous, with smaller margins along the right edge of the illuminated area (Fig. 6d). These results show that the seven-pattern sequence provides locally distinctive intensity information for stereo matching across much of the illuminated surface in this acquisition. The seven stereo image pairs and the MATLAB code used to generate the correlation maps in Fig. 6(c,d) are available on Zenodo [16].

## 6. Conclusion and Outlook

We designed and fabricated an irregular lens array for an electronic-free pattern projection and evaluated the resulting illumination patterns in a stereo imaging experiment. Across much of the illuminated surface, the seven-pattern sequence produced a correlation maximum that was clearly separated from competing matches, even when the search extended across the full right camera view. This result supports the use of the projected patterns for stereo correspondence, a prerequisite for triangulation-based 3D measurement. The next step is to evaluate the pattern generator in a calibrated stereo endoscope by quantify surface coverage and depth measurement errors across the intended working-distance range.

### Funding

This work has been supported by German Federal Ministry of Research, Technology and Space (BMFTR) within the Research Program Quantum Systems, program ’3DVens’ under grant numbers 13N16890 and 01N123013C.

### Conflicts of interest

The authors declare that they have no competing interests.

### Author contribution statement

T.F.-P. and A. B. conceived and designed the irregular lens array. G.P. fabricated the molding tool and array. He photographed the molding tool and performed the white light interferometric measurement. A.W.S. performed the stereo measurements with the endoscope and analyzed the stereo correspondence data. T.F.-P. and A.W.S. drafted the manuscript. C.F. contributed to the writing and revision of the manuscript. All authors (T.F.-P., A.B., G.P., C.F. and A.W.S.) read and approved the final manuscript.